\documentclass[prl,aps,reprint,amsmath,amssymb]{revtex4-2}

\usepackage{graphicx}
\usepackage{bm}
\usepackage{siunitx}

\begin{document}
\author{Vishikh Athavale}
\email{corresponding author: vishikh@lanl.gov}
\author{Sergei Tretiak}
\author{Anders M. N. Niklasson}
\email{corresponding author: amn@lanl.gov}
\affiliation{Theoretical Division, Los Alamos National Laboratory,
Los Alamos, New Mexico 87545, USA}

\title{Many-Electron Shadow Molecular Dynamics}

\begin{abstract}
In {\it ab initio} molecular dynamics simulations for ground and excited states, energies and forces are obtained from electronic-structure calculations. For explicit many-electron Hamiltonians, these calculations involve costly iterative solutions of high-dimensional eigenvalue problems, which must be tightly converged at every time step to ensure stable, conservative dynamics.
Here, we introduce a many-electron shadow molecular dynamics framework that circumvents this computational bottleneck by introducing an approximate shadow energy functional whose variational stationary solutions approximate the exact many-electron eigenstates. The stationary solutions are obtained from quasi-diagonal systems of linear equations, avoiding costly iterative eigensolvers and the associated convergence and stability problems. The shadow energy functional is constructed through a partial linearization around an approximate electronic eigenstate, which is propagated alongside the atoms within an extended-Lagrangian framework, where harmonic forces keep it near the exact eigensolution. We demonstrate the framework for excited-state dynamics, including nonadiabatic trajectory surface hopping, where it closely reproduces tightly converged conventional reference simulations.
\end{abstract}

\maketitle
Atomistic molecular dynamics (MD) simulations in both ground and excited electronic states are central to our understanding of solids and molecular systems
\cite{RCar85,PCarloni02,DFrenkel02,AVoter02,RIftimie05,Martinez2006,marx_hutter_2009,MKarplus14,TJMartinez18,Nelson20}.
In \emph{ab initio} Born-Oppenheimer MD, the energies and interatomic forces are obtained from electronic structure calculations \cite{marx_hutter_2009}. For explicit many-electron Hamiltonians, this typically involves solving a high-dimensional, time-independent Schr\"{o}dinger equation using iterative eigensolvers such as the Davidson method \cite{Davidson1975,Sleijpen2000}, with tight convergence required at every time step to ensure stable, conservative dynamics.

Here, we introduce an alternative approach based on the variational formulation of the many-electron Schr\"{o}dinger equation, where the electronic eigenstates are the stationary solutions of an energy functional. 
By partially linearizing this functional around an approximate electronic eigenstate, we construct a nearby energy functional whose exact stationary solution is obtained from a quasi-diagonal system of linear equations. 
This eliminates the need to iteratively solve the many-electron Schr\"{o}dinger equation at each MD time step, reducing the computational cost and avoiding the problems associated with incomplete electronic convergence. 

The stationary value of the approximate energy functional defines a \emph{shadow} potential energy surface, whose exact gradients provide  stable, conservative dynamics. We refer to this approach as many-electron \emph{shadow} MD. The approximate electronic state used for the linearization is treated as an auxiliary dynamical variable and propagated alongside the nuclei within an extended-Lagrangian framework \cite{HCAndersen80,SNose84,RCar85,ANiklasson08}, with harmonic restoring forces driving it toward the exact electronic eigenstate. In this way the shadow potential closely tracks the exact reference potential energy surface. 

Our approach follows the principle of backward error analysis, replacing an approximate solution to the original problem with an exact solution to a nearby approximate problem. This principle also underlies symplectic integration schemes \cite{HYoshida90,CGrebogi90,SToxvaerd94,JGans00,BJLeimkuhler07,RDEngle05}, where numerical trajectories closely follow those of a nearby \emph{shadow} Hamiltonian, explaining their long-term energy stability. Unlike these integration-generated shadow Hamiltonians, however, we construct a shadow potential directly from an electronic variational principle, independent of the choice of integration scheme.

Previous formulations of electronic shadow potentials have been based on effective single-particle theories, such as Kohn-Sham density functional and Hartree-Fock methods \cite{ANiklasson21b,ANiklasson23}.  In contrast, the present framework is formulated directly in terms of many-electron Hamiltonians and wavefunctions, allowing for an explicit treatment of electron correlations.
We will demonstrate the method for configuration-interaction singles (CIS) excited states, both for single-surface adiabatic dynamics and nonadiabatic trajectory surface hopping.

We first consider a many-electron Hamiltonian operator, $\hat{H}$, and a wavefunction, $\Psi$ \cite{THelgaker02}. The corresponding Rayleigh-Ritz variational energy functional \cite{Fernandez2025}, with a Lagrange multiplier, $\lambda$, enforcing normalization, is
\begin{equation}
\mathcal{E}(\Psi,\lambda) = \langle \Psi | \hat{H} | \Psi \rangle -\lambda \big(\langle \Psi | \Psi \rangle - 1\big),
\label{Eq:LinEnergyFunc}
\end{equation}
where we use standard bra-ket notation. Stationarity with respect to $\Psi$ and $\lambda$ gives the time-independent Schr\"{o}dinger equation and the normalization constraint,
\begin{align}
\hat{H} | \Psi \rangle &= E | \Psi \rangle, \qquad \langle \Psi | \Psi \rangle = 1,
\label{Eq:SE}
\end{align}
which define the corresponding Born-Oppenheimer potential-energy surface,
\begin{equation}
U_{\rm BO}(\mathbf R) = V(\mathbf R) + \langle \Psi | \hat{H} | \Psi \rangle.
\label{eq:BOpot}
\end{equation}
Here, $V(\mathbf R)$ contains the $\Psi$-independent potential, i.e.\ the ion-ion repulsion, for nuclei at positions $\mathbf R=\{\mathbf R_i\}$. The Born-Oppenheimer potential then determines the dynamics through Newton's equation of motion,
\begin{equation}
    M_i {\bf \ddot R}_i =  - \nabla_{{\bf R}_i}U_{\rm BO}({\bf R}). 
\end{equation}


In conventional \emph{ab initio} MD, insufficient convergence of the electronic wavefunction can lead to nonconservative forces, numerical instabilities, and energy drifts. This is particularly problematic when the initial guess for the iterative solution is extrapolated from previous time steps \cite{DRemler90,PPulay04,ANiklasson06}. 
The many-electron shadow MD presented here avoids these repeated iterative eigensolutions while providing conservative forces and a stable dynamics at low computational cost.

To construct the proposed shadow dynamics, we first split the Hamiltonian in two parts, $\hat{H} = \hat{H}^{(1)} + \hat{H}^{(2)}$, choosing \(\hat{H}^{(1)}\) to be, for example, the effective one-electron Hamiltonian and \(\hat{H}^{(2)}\) to contain the remaining, typically more computationally demanding, two-electron contributions.
Then, we partially linearize $\mathcal{E}(\Psi,\lambda)$ in Eq.\ (\ref{Eq:LinEnergyFunc}) around an approximate eigenstate $\Phi \approx \Psi$,
\begin{align}
\widetilde{\mathcal{E}}(\Psi,\Phi,\lambda) &= \langle \Psi | \hat{H}^{(1)} | \Psi \rangle + \langle \Phi | \hat{H}^{(2)} |\Phi \rangle + \langle \Psi- \Phi | \hat{H}^{(2)} |\Phi \rangle  \nonumber \\ 
&+ \langle \Phi | \hat{H}^{(2)} |\Psi - \Phi \rangle -\lambda \big(\langle \Phi | 2\Psi -  \Phi \rangle - 1 \big). \label{Eq:ShadowEnergy}
\end{align}
From the stationary conditions with respect to $\Psi$ and $\lambda$, we get the $\Phi$-dependent eigenpair solution, $\Psi_\Phi \equiv \Psi[\Phi]$ and $\lambda_\Phi \equiv \lambda[\Phi]$, in terms of a linear system of equations,
\begin{align}
\begin{bmatrix}
\hat{H}^{(1)} & - | \Phi \rangle \\
2 \langle \Phi | & 0
\end{bmatrix}
\begin{bmatrix}
| \Psi_\Phi \rangle \\
\lambda_\Phi
\end{bmatrix}
&=
\begin{bmatrix}
- \hat{H}^{(2)} | \Phi \rangle \\
\langle \Phi | \Phi \rangle + 1
\end{bmatrix}, \label{Eq:LinearPsi}
\end{align}
which defines the shadow Born-Oppenheimer potential,
\begin{align}
\mathcal{U}_{\rm BO}(\mathbf{R},\Phi) = V(\mathbf{R}) + \widetilde{\mathcal{E}}\big(\Psi_\Phi,\Phi,\lambda_\Phi\big). \label{Eq:MB_SBOPOT}
\end{align}

Equation~(\ref{Eq:LinearPsi}), which defines the shadow problem, replaces the time-independent Schr\"{o}dinger equation in Eq.~(\ref{Eq:SE}). For a suitable splitting of $\hat{H}$, Eq.~(\ref{Eq:LinearPsi}) is substantially easier to solve than the original eigenvalue problem. In the present applications we chose $\hat{H}^{(1)}$ to contain only effective one-electron contributions such that ${\hat H}^{(1)}$ has a diagonal representation. Then Eq.~(\ref{Eq:LinearPsi}) yields a quasi-diagonal linear system of equations that can be solved directly in a single step, without iterative diagonalization and its associated convergence issues.

When $\Phi$ is close to the exact stationary state $\Psi$, $\mathcal{U}_{\rm BO}({\bf R},\Phi)$ approximates $U_{\rm BO}({\bf R})$ with an error of $\mathcal{O}(|\Phi-\Psi_\Phi|^2)$ or $\mathcal{O}(|\Phi-\Psi|^2)$. During MD, this accuracy is maintained by propagating $\Phi(t)$ as an auxiliary dynamical variable in a harmonic oscillator with fictitious mass $m$ and frequency $\omega$, centered on the instantaneous exact eigenstate $\Psi({\bf R}(t))$. This is achieved through an extended-Lagrangian formulation \cite{HCAndersen80,SNose84,RCar85,ANiklasson08},
\begin{align}
\mathcal{L}({\bf R},{\bf \dot R},X, \dot{X}) &= \frac{1}{2} \sum_i M_i | \dot{\mathbf{R}}_i |^2 - \mathcal{U}_{\rm BO}(\mathbf{R},\Phi) + \frac{1}{2} m \langle \dot{X} | \dot{X} \rangle \nonumber \\
&\quad \quad \quad - \frac{1}{2} m \omega^2 \langle f(X)  | \hat{\cal T}| f(X) \rangle.
\label{eq:xl_bomd}
\end{align}
The last two terms describe the extended harmonic oscillator, for which the dynamical variable $X$ and residual function $f(X)$ can be defined in different ways, e.g.
\begin{equation}
\begin{aligned}
X&\equiv\{\Phi\}, &
f(X)&\equiv\Psi_\Phi-\Phi,\\
X&\equiv \{\Phi,\nu\}, &
f(X)&\equiv
\begin{bmatrix}
\hat H|\Phi\rangle-\nu|\Phi\rangle\\
\langle\Phi|\Phi\rangle-1
\end{bmatrix},
\end{aligned}
\end{equation}
where $\nu$ is a Lagrange multiplier for normalization. Both residuals vanish at the exact stationary eigensolution.

The metric tensor of the harmonic potential is defined as $\hat{\cal T}=\hat{\cal K}^\dagger\hat{\cal K}$, where $\hat{\cal K}=\hat{\cal J}^{-1}$ and $\hat{\cal J}=\delta f(X)/\delta X$ is the residual Jacobian \cite{ANiklasson20,ANiklasson20b}.
Deriving the Euler-Lagrange equations of motion for ${\cal L}$ in an adiabatic Born-Oppenheimer-like limit, where $\omega\to\infty$ with $m\omega = {\rm constant}$ and $|f(X)|=\mathcal{O}(\omega^{-2})=\mathcal{O}(\Delta t^2)$ \cite{ANiklasson21b}, we get
\begin{align}
M_i\ddot{\mathbf R}_i &=
-\nabla_{{\bf R}_i}\mathcal{U}_{\rm BO}(\mathbf R,\Phi)\big|_\Phi , \label{eq:shadowMD}\\
\hat{\cal J}|\ddot X\rangle &= -\omega^2|f(X)\rangle . \label{eq:Phi}
\end{align}
Together with Eq.\ (\ref{Eq:LinearPsi}) and the shadow potential in Eq.\ (\ref{Eq:MB_SBOPOT}), these equations define our many-electron shadow-MD framework, the main result of this Letter. They are exact in the continuous-time limit, as the integration time step $\Delta t\to0$, and retain the structure of earlier extended-Lagrangian shadow Born-Oppenheimer MD for effective single-particle theories \cite{ANiklasson21b}. Existing initialization and integration schemes therefore remain applicable \cite{ANiklasson21b}.
Generalization of shadow MD to multi-state-propagation is straightforward (see Eq.~\ref{Eq:ShadowEnergy_MultipleStates} below).

\begin{figure*}[t]
    \includegraphics[width=0.9\textwidth]{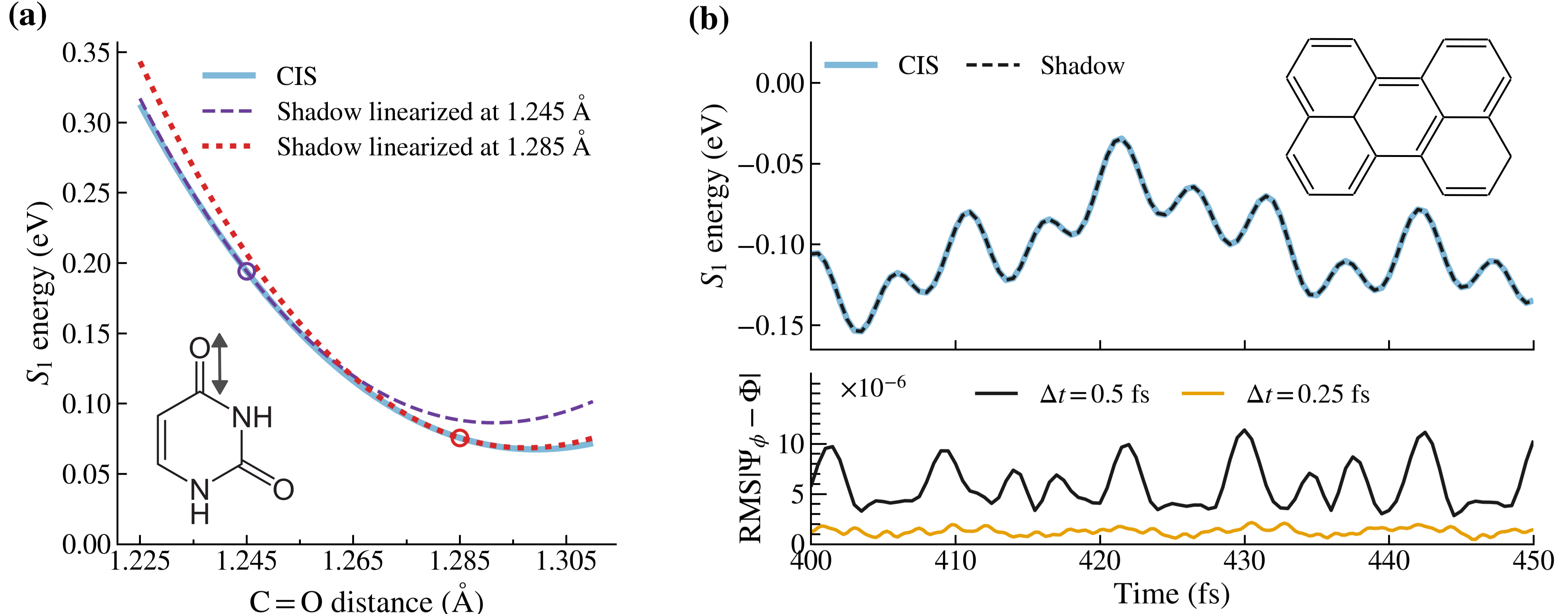}
    \caption{(a) Shadow potential-energy surfaces for the first excited state, $S_1$, of uracil along a C=O bond-stretching coordinate, compared with the CIS reference. 
    The two shadow potentials are constructed using fixed CIS amplitudes at bond lengths
    of 1.245 and 1.285~\AA\ (open circles) as linearization points.
    (b) A 50~fs Snapshot of an $S_1$ excited-state shadow-MD trajectory of perylene. Upper panel: Shadow potential (dashed) and CIS reference (wide translucent line) following the same shadow MD trajectory that is integrated with a scalar approximation of ${\cal J}$ in Eq.\ (\ref{eq:Phi}). Lower panel: RMS residual of shadow CIS amplitudes $f(X)=\Psi_\Phi-\Phi$, at two different integration time steps. }
    \label{fig:fig1}
\end{figure*}

A natural application of the many-electron shadow MD framework presented above is excited-state MD based on the widely used linear-response time-dependent self-consistent field theory within the Tamm-Dancoff approximation (TDA) \cite{Dreuw2005}. For a Hartree-Fock reference, this is equivalent to configuration interaction singles (CIS), in which the many-electron wavefunction is expanded in the space of singly excited Slater determinants. We will use this CIS-based formulation to demonstrate the many-electron shadow MD with $X\equiv \Phi$ and $f(X)\equiv \Psi_\Phi-\Phi$.

Within the CIS excited state theory, the many-electron wavefunction \(\Psi\) is represented by a vector of transition amplitudes \{\(\Psi_{i}^{a}\}\), corresponding to excitations from occupied molecular orbitals \(i\) to virtual molecular orbitals \(a\). Eq.~\eqref{Eq:SE} then takes the familiar form of the CIS eigenvalue problem $H\Psi=\Omega\Psi$,  where \(\Omega\) is the excitation energy, relative to the ground state Hartree-Fock energy. The CIS Hamiltonian naturally admits the partitioning $H=H^{(1)}+H^{(2)}$ introduced above. In the canonical molecular orbital basis, the effective one-electron term is diagonal, $H^{(1)}_{ia,jb}=(\epsilon_a-\epsilon_i)\delta_{ij}\delta_{ab}$, where \(\epsilon_i\) and \(\epsilon_a\) are the energies of the occupied and virtual orbitals, respectively. The two-electron contribution is given by $H^{(2)}_{ia,jb}=2(ia|jb)-(ij|ab)$ for close-shell singlet excitations \cite{Dreuw2005}. 
With \(\Phi\) representing an approximate vector of CIS transition amplitudes, the shadow solution \(\Psi_\Phi\) is obtained directly from the quasi-diagonal linear system in Eq.~(\ref{Eq:LinearPsi}), without iterative diagonalization of the CIS Hamiltonian. The excited-state shadow potential is given as in Eq.~(\ref{Eq:MB_SBOPOT}), with $V({\bf R})$ equal to the Hartree-Fock ground-state energy.

Our demonstrations are based on semiempirical AM1 Hamiltonian \cite{stewart:1985:Development} implemented in the open-source PYSEQM software package \cite{ZGuoqing20, VAthavale25} with details on the calculations given in the Refs.~\citenum{VAthavale26a,VAthavale26b} and in the Supporting Information (SI). Extension to linear-response time-dependent density functional theory (TDDFT)/TDA, which has the same mathematical structure as CIS, is straightforward \cite{Dreuw2005}.

We begin by examining the accuracy of the shadow potential for fixed linearization points. Figure~\ref{fig:fig1}(a) shows the potential-energy surface of the first singlet excited state, $S_1$, for uracil along a C=O bond-stretching coordinate, with a minimum near 1.30~\AA. 
Two shadow potentials are constructed using converged CIS amplitudes at different bond lengths as fixed linearization points, $\Phi$. At each geometry, $\Psi_\Phi$ is obtained from Eq.~(\ref{Eq:LinearPsi}) and the shadow potential is evaluated according to
Eq.~(\ref{Eq:MB_SBOPOT}). 
Both shadow potentials closely follow the full CIS Born-Oppenheimer reference, Eq.\ (\ref{eq:BOpot}), over broad regions around their linearization points. The shadow potential is therefore relatively insensitive to errors in the approximate CIS amplitudes used for the partial linearization in Eq.~(\ref{Eq:ShadowEnergy}). Consequently, in shadow MD, the extended electronic degrees of freedom, $X(t)$, in Eq.~(\ref{eq:Phi}) can tolerate relatively coarse approximations to the Jacobian ${\cal J}$, such as a scalar or a low-rank Krylov-subspace expansion. This provides a significant speedup of the MD simulations.

To demonstrate the efficiency of shadow MD, we simulate the nuclear motion on the $S_1$ surface of perylene, which is well separated from the higher excited states. Using a fixed scalar approximation to ${\cal J}$, shadow MD requires only a single evaluation of the two-electron Coulomb-exchange integrals per time step, which is the dominant computational cost.
Figure~\ref{fig:fig1}(b) shows a 50~fs segment of the trajectory. 
The shadow potential closely follows the CIS reference calculated along the same trajectory. The reference calculation, based on an iterative Davidson diagonalizer, required an average of 7 two-electron integral evaluations per MD step. 
The lower panel shows the root-mean-square (RMS) of the CIS amplitude residual, $f(X)$, for two integration time steps, $\Delta t$. The residuals, which determines how well the shadow potential follows the reference potential during shadow MD, remain small throughout both simulations, with their average magnitudes scaling approximately as $|f(X)|\propto\Delta t^2$.

\begin{figure*}[t]
    \centering
    \includegraphics[width=0.9\textwidth]{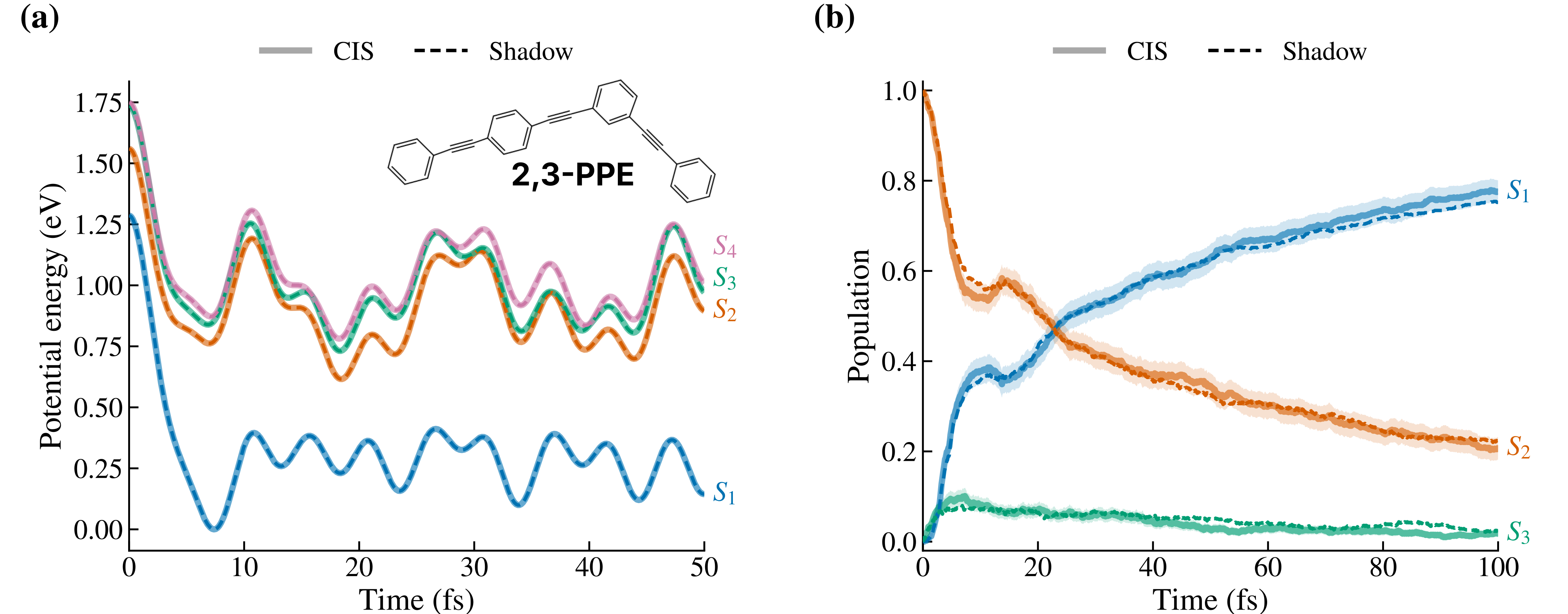}
    \caption{Shadow MD of 2,3-PPE reproduces the CIS excited-state manifold and nonadiabatic population transfer.
(a)~Shadow MD on first excited state, $S_1$, together with the four lowest excited states propagated simultaneously. Dashed lines show shadow energies of the four excited state surfaces, $S_1$–$S_4$, and wide translucent lines the fully converged CIS references. The maximum deviation is $<0.05$~meV. 
(b) Ensemble-averaged populations of $S_1$–$S_3$ from surface hopping over 100 fs, comparing shadow MD (dashed) with the CIS reference (wide translucent lines). Shaded bands indicate 95\% confidence intervals of the CIS ensemble.}
    \label{fig:fig2}
\end{figure*}

A more challenging application of many-electron shadow MD is nonadiabatic dynamics where electronic states can become strongly coupled as the nuclei evolve. Trajectory surface hopping is a widely used method to model such dynamics by allowing stochastic
transitions between potential-energy surfaces \cite{JCTully90,Subotnik2016}. This requires the simultaneous propagation of multiple electronic states and the evaluation of their nonadiabatic couplings.

To propagate multiple electronic states, we generalize the shadow energy functional in Eq.~(\ref{Eq:ShadowEnergy}) to include mutual orthonormality constraints,
\begin{align}
\widetilde{\mathcal{E}}({\boldsymbol \Psi},{\boldsymbol \Phi},{\boldsymbol \lambda}) &= 
\sum_n\langle \Psi_n | \hat{H}^{(1)} | \Psi_n \rangle + \langle \Phi_n | \hat{H}^{(2)} |\Phi_n \rangle \nonumber \\ 
&+ \langle \Psi_n - \Phi_n | \hat{H}^{(2)} |\Phi_n \rangle  
+ \langle \Phi_n | \hat{H}^{(2)} |\Psi_n - \Phi_n \rangle \nonumber  \\
&- \sum_{n \le m} \lambda_{nm} \big(\langle \Phi_n | 2\Psi_m -  \Phi_m \rangle - \delta_{nm} \big), \label{Eq:ShadowEnergy_MultipleStates}
\end{align}
where the Lagrange multipliers, ${\boldsymbol \lambda}$, form a lower triangular matrix enforcing ordered orthonormality, for example, from lower to higher state labels. This avoids potential difficulties associated with degeneracies and state crossings along a trajectory, although alternative approaches to enforce orthonomality are possible.
The stationary solutions are again obtained from quasi-diagonal linear systems, i.e.\ as in Eq.\ (\ref{Eq:LinearPsi}), but now with low-rank corrections arising from multiple orthonormality constraints.

We demonstrate multiple-state propagation using 2,3-poly phenylene ethynylene (2,3-PPE), which exhibits several closely spaced excited states. 
We first perform shadow MD on the $S_1$ surface while simultaneously propagating the four lowest excited states. We approximate the Jacobian in Eq.~(\ref{eq:Phi}) using a preconditioned low-rank Krylov-subspace expansion (see SI).
Figure~\ref{fig:fig2}(a) compares the four shadow potential-energy surfaces with fully converged CIS energies evaluated at the same nuclear geometries demonstrating that accurate energies can be maintained for multiple electronic states.

We next simulate nonadiabatic relaxation in 2,3-PPE using trajectory surface hopping with many-electron shadow MD. 
The stationary shadow solutions, $\Psi_{\Phi,n}$ for each surface $n$, provide the electronic states used in the surface-hopping algorithm. The time-derivative couplings are obtained from wavefunction overlaps between these states at successive time steps \cite{VAthavale26b}.
This avoids explicit division by electronic energy gaps, although the nonadiabatic couplings may still be sensitive to errors in the shadow states near degeneracies.
Further computational details are provided in the SI.
Figure \ref{fig:fig2}(b) compares the resulting ensemble-averaged populations from shadow MD with those from trajectory surface hopping with from CIS reference calculations. The close agreement is within the expected statistical variations.

The reference CIS surface-hopping dynamics, based on iterative Davidson diagonalization, required an average of 15.4 two-electron integral evaluations per MD step. In contrast, the shadow MD required only three Coulomb-exchange evaluations per MD step, using one to construct the shadow states and two for a low-rank approximation of ${\cal J}^{-1}$. This represents a fivefold reduction in the number of two-electron evaluations that dominate the computational workload.

To summarize, we have introduced a many-electron shadow MD framework based on the principle of backward error analysis, in which repeated iterative solutions of the time-independent many-electron Schr\"{o}dinger equation are replaced by the exact solution of a quasi-diagonal system of linear equations. This avoids electronic convergence problems and substantially reduces the computational cost while enabling stable molecular dynamics with conservative forces on a shadow potential that closely tracks the exact reference potential energy surface.

We demonstrated the approach for CIS excited states, accurately reproducing both single-surface adiabatic dynamics and nonadiabatic population transfer. This was achieved with substantially fewer computationally demanding two-electron Coulomb-exchange contractions per MD time step.
The framework extends naturally to linear-response TDDFT and more general configuration-interaction and active-space methods. Many-electron shadow MD thus opens a path toward adiabatic and nonadiabatic simulations of larger systems, over longer time scales, and with more accurate treatments of explicit many-electron correlations than are currently computationally feasible.

{\it Acknowledgments.}---This work was supported by the U.S. Department of Energy Office of Basic Energy Sciences (FWP LANLE8AN) and by the U.S. Department of Energy through Los Alamos National Laboratory. We gratefully acknowledge discussions with Ilia Mazin. Los Alamos National Laboratory is operated by Triad National Security, LLC, for the National Nuclear Security Administration of the U.S. Department of Energy under Contract No.~892333218NCA000001.

{\it Data availability.}---The data supporting the findings of this study are available from the corresponding authors upon reasonable request. The computational methodology developed in this work is implemented in the open-source PYSEQM software package (Refs.~\citenum{VAthavale25,VAthavale26b}). All computational details necessary to reproduce the results are provided in the Supplementary Information.
\bibliographystyle{apsrev4-2}
\bibliography{References,SEDACS,References_new}

\end{document}


\title{Supplementary Material for: Many-Electron Shadow Molecular Dynamics}

\author{Vishikh Athavale}
\author{Sergei Tretiak}
\author{Anders M. N. Niklasson}
\affiliation{Theoretical Division, Los Alamos National Laboratory,
Los Alamos, New Mexico 87545, USA}

\maketitle

\renewcommand{\thesection}{S\arabic{section}}
\renewcommand{\thesubsection}{\thesection.\arabic{subsection}}
\renewcommand{\theequation}{S\arabic{equation}}
\renewcommand{\thefigure}{S\arabic{figure}}
\renewcommand{\thetable}{S\arabic{table}}


\section{Multistate shadow energy formulation}
\label{sec:si_multistate}
Starting from the multistate shadow energy functional in the main text in Equation~(12),
we derive the stationary equations for a set of $N_s$ electronic states.
Variation of the multistate shadow energy functional \(\widetilde{\mathcal{E}}\) with respect to $\Psi_m$ and $\lambda_{nm}$ gives
\begin{align}
 \hat H^{(1)}|\Psi_{\Phi,m}\rangle
 -\sum_{n=1}^{m}|\Phi_n\rangle\lambda_{nm}
 &=-\hat H^{(2)}|\Phi_m\rangle,
 \label{eq:si_stat_upper}\\
 \langle\Phi_n|\Psi_{\Phi,m}\rangle
 &=\frac{1}{2}\left(\delta_{nm}+\langle\Phi_n|\Phi_m\rangle\right),
 \qquad n\leq m.
 \label{eq:si_stat_lower}
\end{align}
To write these equations in matrix form, we collect the auxiliary bras
and the corresponding Lagrange multipliers for state $m$ as
\begin{equation}
 N_m=\begin{bmatrix}
 \langle\Phi_1|\\ \vdots\\ \langle\Phi_m|
 \end{bmatrix},\qquad
 \boldsymbol\lambda_m=\begin{bmatrix}
 \lambda_{1m}\\ \vdots\\ \lambda_{mm}
 \end{bmatrix},\qquad
 \mathbf c_m=\frac{1}{2}(\mathbf e_m+N_m|\Phi_m\rangle),
 \label{eq:si_constraint_objects}
\end{equation}
where $\mathbf e_m$ is the $m$-th unit vector,
$(\mathbf e_m)_n=\delta_{nm}$, and $N_m|\Phi_m\rangle$ is the vector with
entries $\langle\Phi_n|\Phi_m\rangle$. Thus, $(\mathbf c_m)_n$ is the
right-hand side of Equation~\eqref{eq:si_stat_lower}.
The multistate extension of the single-state linear
system in the main text (Equation~(6)) then becomes
\begin{equation}
 \begin{bmatrix}
 \hat H^{(1)}&-N_m^\dagger\\ N_m&0
 \end{bmatrix}
 \begin{bmatrix}|\Psi_{\Phi,m}\rangle\\\boldsymbol\lambda_m\end{bmatrix}
 =\begin{bmatrix}-\hat H^{(2)}|\Phi_m\rangle\\\mathbf c_m\end{bmatrix}.
 \label{eq:si_bordered}
\end{equation}
If the inverse of $\hat H^{(1)}$ can be applied efficiently, we can
solve for the electronic states \(|\Psi_{\Phi}\rangle\). From the first row,
\begin{equation}
 |\Psi_{\Phi,m}\rangle=(\hat H^{(1)})^{-1}
 \left[N_m^\dagger\boldsymbol\lambda_m-\hat H^{(2)}|\Phi_m\rangle\right].
 \label{eq:si_direct_state}
\end{equation}
Substitution into the second row yields
\begin{align}
 S_m\boldsymbol\lambda_m
 &=\mathbf c_m+N_m(\hat H^{(1)})^{-1}\hat H^{(2)}|\Phi_m\rangle,
 \label{eq:si_direct_multiplier}\\
 S_m&=N_m(\hat H^{(1)})^{-1}N_m^\dagger.
 \label{eq:si_constraint_matrix}
\end{align}
The stationary state \(|\Psi_{\Phi,m}\rangle\) is thus obtained by solving an $m\times m$ linear
system for the Lagrange multipliers and substituting the result into
Equation~(\ref{eq:si_direct_state}). The cost of applying \((H^{(1)})^{-1}\) depends on the representation of \(H^{(1)}\); in the CIS application below, \(H^{(1)}\) is diagonal in the molecular orbital basis.

\subsection{State-specific shadow energies}

The multistate shadow energy functional presented in the main text can be written as a sum of
state-specific functionals,
\begin{equation}
 \widetilde{\mathcal E}
 (\boldsymbol\Psi,\boldsymbol\Phi,\boldsymbol\lambda)
 =\sum_{m=1}^{N_s}
 \widetilde{\mathcal E}_m
 (\Psi_m,\boldsymbol\Phi,\boldsymbol\lambda_m),
\end{equation}
where
\begin{align}
 \widetilde{\mathcal E}_m
 &=\langle\Psi_m|\hat H^{(1)}|\Psi_m\rangle
 +2\langle\Psi_m|\hat H^{(2)}|\Phi_m\rangle
 -\langle\Phi_m|\hat H^{(2)}|\Phi_m\rangle
 -\sum_{n=1}^{m}\lambda_{nm}
 \big(\langle\Phi_n|2\Psi_m-\Phi_m\rangle
 -\delta_{nm}\big).
 \label{eq:si_row_functional}
\end{align}
for real-valued electronic states and Hamiltonian matrix elements.
For fixed auxiliary states $\boldsymbol\Phi$, each state-specific
shadow energy functional is stationary with respect to $\Psi_m$ and
$\boldsymbol\lambda_m$, with the stationary conditions given by
Equations~(\ref{eq:si_stat_upper}) and
(\ref{eq:si_stat_lower}).

The state-specific shadow energy is defined by evaluating
$\widetilde{\mathcal E}_m$ at its stationary solution.
Since the constraint terms vanish at stationarity, we obtain
\begin{align}
 \widetilde E_m(\mathbf R,\boldsymbol\Phi)
 &=\langle\Psi_{\Phi,m}|\hat H^{(1)}|\Psi_{\Phi,m}\rangle
 +2\langle\Psi_{\Phi,m}|\hat H^{(2)}|\Phi_m\rangle
 -\langle\Phi_m|\hat H^{(2)}|\Phi_m\rangle.
 \label{eq:si_state_energy}
\end{align}
The corresponding shadow potential-energy surface is
\begin{equation}
 \mathcal U_{{\rm BO},m}(\mathbf R,\boldsymbol\Phi)
 =V(\mathbf R)+\widetilde E_m(\mathbf R,\boldsymbol\Phi).
 \label{eq:si_state_potential}
\end{equation}
In general, the shadow energy $\widetilde E_m$ differs from
the diagonal Lagrange multiplier $\lambda_{mm}$.

\section{Shadow formulation for configuration interaction singles}
\label{sec:si_cis}

\subsection{CIS excitation amplitudes and Hamiltonian partitioning}

Within the Tamm-Dancoff approximation to linear-response time-dependent
self-consistent field theory, an excitation is characterized by its
excitation energy $\Omega_m$ and occupied-virtual excitation amplitudes.
For a Hartree-Fock reference, this is equivalent to configuration
interaction singles (CIS). A normalized singlet CIS eigenstate can be
written as
\begin{equation}
 |\Psi_m\rangle=\sum_{ia}\xi_{m,ia}^{\rm ref}|\chi_i^a\rangle,
 \qquad \sum_{ia}|\xi_{m,ia}^{\rm ref}|^2=1,
 \label{eq:si_cis_wavefunction}
\end{equation}
where $i,j$ and $a,b$ denote occupied and virtual molecular
orbitals, respectively, and $|\chi_i^a\rangle$ is a
spin-adapted singly excited configuration. The reference
amplitudes satisfy the CIS eigenvalue equation
\begin{equation}
 \sum_{jb}H_{ia,jb}\xi_{m,jb}^{\rm ref}
 =\Omega_m\xi_{m,ia}^{\rm ref}.
 \label{eq:si_cis_eigenproblem}
\end{equation}
Here $H$ is the CIS excitation Hamiltonian, i.e., the electronic
Hamiltonian projected in the space of singly excited Slater determinants, relative to the Hartree-Fock reference energy.

The singlet CIS Hamiltonian has the partitioning $H=H^{(1)}+H^{(2)}$, with
\begin{align}
 H^{(1)}_{ia,jb}&=(\epsilon_a-\epsilon_i)\delta_{ij}\delta_{ab},
 \label{eq:si_cis_h1}\\
 H^{(2)}_{ia,jb}&=2(ia|jb)-(ij|ab),
 \label{eq:si_cis_h2}
\end{align}
where $\epsilon_p$ are the canonical orbital energies and $(pq|rs)$
denotes a two-electron integral in chemists' notation.
We use the shorthand $D=H^{(1)}$ for the diagonal orbital-energy-gap
matrix and $G$ for the linear Coulomb-exchange operator, such that
\begin{equation}
 [G(u)]_{ia}=\sum_{jb}\big[2(ia|jb)-(ij|ab)\big]u_{jb},
 \qquad (Du)_{ia}=(\epsilon_a-\epsilon_i)u_{ia}.
 \label{eq:si_cis_response}
\end{equation}
The application of $D$ or its inverse is an elementwise operation,
whereas $G(u)$ requires evaluating the two-electron integrals. 
This motivates retaining the $D$ contribution
exactly and linearizing the contribution associated with $G$.

\subsection{Stationary CIS shadow solutions and excitation energies}

We now express the general equations of Sec.~\ref{sec:si_multistate}
in terms of CIS excitation amplitudes. Let $\eta_m$ and $\xi_m$
denote the amplitudes representing the auxiliary state $\Phi_m$ and
the stationary shadow state $\Psi_{\Phi,m}$, respectively:
\begin{equation}
 |\Phi_m\rangle=\sum_{ia}\eta_{m,ia}|\chi_i^a\rangle,
 \qquad |\Psi_{\Phi,m}\rangle=\sum_{ia}\xi_{m,ia}|\chi_i^a\rangle.
 \label{eq:si_cis_shadow_states}
\end{equation}
The reference CIS amplitudes are denoted $\xi_m^{\rm ref}$ to distinguish
them from the stationary shadow amplitudes $\xi_m$. We suppress the
explicit dependence $\xi_m[\boldsymbol\eta]$ where it is unambiguous.
Each amplitude is treated as a vector in an $N_{\rm ph}=N_{\rm occ}
N_{\rm virt}$ dimensional particle-hole space.

In this representation the orthonormalization constraint matrix and right-hand side in
Equation~(\ref{eq:si_constraint_objects}) are
\begin{equation}
 N_m=\begin{bmatrix}\eta_1^\dagger\\\vdots\\\eta_m^\dagger\end{bmatrix},
 \qquad \mathbf c_m=\tfrac12(\mathbf e_m+N_m\eta_m).
 \label{eq:si_cis_N}
\end{equation}
Equation~(\ref{eq:si_bordered}) now reads
\begin{equation}
 \begin{bmatrix}D&-N_m^\dagger\\N_m&0\end{bmatrix}
 \begin{bmatrix}\xi_m\\\boldsymbol\lambda_m\end{bmatrix}
 =\begin{bmatrix}-G(\eta_m)\\\mathbf c_m\end{bmatrix}.
 \label{eq:si_cis_bordered}
\end{equation}
The stationary amplitudes are evaluated using
\begin{align}
 S_m\boldsymbol\lambda_m&=\mathbf c_m+N_mD^{-1}G(\eta_m),
 \qquad S_m=N_mD^{-1}N_m^\dagger,\label{eq:si_cis_lambda}\\
 \xi_m&=D^{-1}[N_m^\dagger\boldsymbol\lambda_m-G(\eta_m)].
 \label{eq:si_cis_xi}
\end{align}
For a non-zero occupied-virtual orbital gap and independent auxiliary
amplitudes, $S_m$ is positive definite. Thus only the small matrix $S_m$ has to be inverted/solved.
Construction of
all stationary shadow amplitudes \(\bm \xi\) requires one application of the
Coulomb-exchange response to auxiliary amplitudes \(\bm\eta\). There is no iterative CIS
eigensolve in this step.

The state-specific shadow energy in Equation~(\ref{eq:si_state_energy}) is now
a shadow excitation energy,
\begin{equation}
 \widetilde\Omega_m=\xi_m^\dagger D\xi_m
 +2\xi_m^\dagger G(\eta_m)-\eta_m^\dagger G(\eta_m).
 \label{eq:si_shadow_omega}
\end{equation}
The corresponding excited-state potential-energy surface is
\begin{equation}
 \mathcal U_{{\rm BO},m}(\mathbf R,\boldsymbol\eta)
 =E_0(\mathbf R)+\widetilde\Omega_m(\mathbf R,\boldsymbol\eta),
 \label{eq:si_cis_potential}
\end{equation}
where $E_0(\mathbf R)$ is the total Hartree-Fock ground-state energy,
including the nuclear repulsion.

\section{Jacobian and inverse-Jacobian approximations for the extended Lagrangian MD}
\label{sec:si_jacobian}

\subsection{Residual and analytical Jacobian}
As shown in the main text, Equation~(11), the auxiliary state is propagated by
\begin{equation}
\hat{\cal J} | \ddot{X} \rangle = - \omega^2 | f(X) \rangle,
\end{equation}
where the residual function is $f(X)=\Psi_\Phi-\Phi$, and \(\mathcal{J}\) is the Jacobian of the residual function. The corresponding kernel is defined as
$\mathcal K=\mathcal J^{-1}$, whose action on the residual
determines the auxiliary electronic acceleration.

For CIS, we first collect the auxiliary and stationary shadow CIS amplitudes
into block vectors
\begin{equation}
 \boldsymbol\eta=\begin{bmatrix}\eta_1\\\vdots\\\eta_{N_s}\end{bmatrix},
 \qquad
 \boldsymbol\xi[\boldsymbol\eta]=
 \begin{bmatrix}\xi_1[\boldsymbol\eta]\\\vdots\\\xi_{N_s}[\boldsymbol\eta]\end{bmatrix},
 \qquad f(\boldsymbol\eta)=\boldsymbol\xi[\boldsymbol\eta]-\boldsymbol\eta, \qquad X \equiv \boldsymbol\eta
 \label{eq:si_residual}
\end{equation}
The equation of motion for the auxiliary amplitudes \(\bm\eta\) then becomes
\begin{equation}
 \mathcal J\ddot{\boldsymbol\eta}=-\omega^2 f(\boldsymbol\eta),
 \qquad \mathcal J=\frac{\partial f}{\partial\boldsymbol\eta}
 =\mathcal J_\xi-I,\qquad
 \mathcal J_\xi=\frac{\partial\boldsymbol\xi}{\partial\boldsymbol\eta}.
 \label{eq:si_electronic_eom}
\end{equation}
The Jacobian acts in the $N_s N_{\rm ph}$ dimensional CIS amplitude space.
The stationary equation for state $\xi_m$ ( Equation~\ref{eq:si_cis_xi})depends only on
$\eta_1,\ldots,\eta_m$. Consequently, its block derivative with respect
to $\eta_n$ vanishes for $n>m$, and the Jacobian has the
block lower-triangular form
\begin{equation}
 \mathcal J_\xi=\begin{bmatrix}
 \mathcal J^\xi_{11}&0&\cdots&0\\
 \mathcal J^\xi_{21}&\mathcal J^\xi_{22}&\cdots&0\\
 \vdots&\vdots&\ddots&\vdots\\
 \mathcal J^\xi_{N_s1}&\mathcal J^\xi_{N_s2}&\cdots&\mathcal J^\xi_{N_sN_s}
 \end{bmatrix},\qquad
 \mathcal J^\xi_{mn}=\frac{\partial\xi_m}{\partial\eta_n}.
 \label{eq:si_jacobian_blocks}
\end{equation}
Although the full Jacobian is large, it is never constructed. Only its action on a trial vector is required.

To obtain the action of the Jacobian, we consider an infinitesimal variation of the auxiliary amplitudes, $\delta\eta_n=v_n$, for all propagated auxiliary states \(\bm\eta\).
Since the rows of $N_m$ consist of the auxiliary amplitudes of states $1,\ldots,m$, its variation is
\begin{equation}
    \delta N_m=V_m=
    \begin{bmatrix}
        v_1^\dagger\\
        \vdots\\
        v_m^\dagger
    \end{bmatrix}.
    \label{eq:si_delta_N}
\end{equation}
The variation in $\mathbf c_m$ is hence
\begin{equation}
    \delta\mathbf c_m
    =\frac{1}{2}
    \left(V_m\eta_m+N_mv_m\right).
    \label{eq:si_delta_c}
\end{equation}
The Coulomb-exchange operator G is linear in its argument and we have, $\delta G(\eta_m)=G(v_m)$.
Differentiating both sides of Equation~(\ref{eq:si_cis_bordered}) gives
\begin{align}
 \begin{bmatrix}D&-N_m^\dagger\\N_m&0\end{bmatrix}
 \begin{bmatrix}\delta\xi_m\\\delta\boldsymbol\lambda_m\end{bmatrix}
 &=\begin{bmatrix}-G(v_m)\\\delta\mathbf c_m\end{bmatrix}
 -\begin{bmatrix}0&-V_m^\dagger\\V_m&0\end{bmatrix}
 \begin{bmatrix}\xi_m\\\boldsymbol\lambda_m\end{bmatrix}\nonumber\\
 &=\begin{bmatrix}V_m^\dagger\boldsymbol\lambda_m-G(v_m)\\
 \delta\mathbf c_m-V_m\xi_m\end{bmatrix}.
 \label{eq:si_jvp_bordered}
\end{align}
Eliminating $\delta\xi_m$ as before yields
\begin{align}
 S_m\delta\boldsymbol\lambda_m
 &=\delta\mathbf c_m-V_m\xi_m
 -N_mD^{-1}[V_m^\dagger\boldsymbol\lambda_m-G(v_m)],
 \label{eq:si_jvp_lambda}\\
 \delta\xi_m&=D^{-1}[V_m^\dagger\boldsymbol\lambda_m
 +N_m^\dagger\delta\boldsymbol\lambda_m-G(v_m)].
 \label{eq:si_jvp_xi}
\end{align}
The exact residual-Jacobian action is therefore
\begin{equation}
 (\mathcal J\mathbf v)_m=\delta\xi_m-v_m.
 \label{eq:si_jvp_final}
\end{equation}
The only additional Coulomb-exchange evaluation needed for a Jacobian action is
$G(\mathbf v)=\{G(v_m)\}_{m=1}^{N_s}$, which can be evaluated over the
states as a batch. All other terms involve elementwise operations and
contractions with the auxiliary and stationary amplitudes.

\subsection{Scalar approximation}

For a sufficiently well-behaved isolated CIS excited state, the Jacobian may be
approximated by a constant scalar multiple of the identity,
$\mathcal J\approx j_0 I$. The corresponding auxiliary equation of
motion is then
\begin{equation}
 \ddot\eta=-\frac{\omega^2}{j_0}(\xi[\eta]-\eta).
 \label{eq:si_scalar_eom}
\end{equation}
This approximation incurs no additional Coulomb-exchange evaluations.
It does not require the Jacobian to be exactly proportional to the
identity. The relevant requirement is that the resulting approximate
restoring dynamics of \(\eta\) remain stable and keep the residual small. For
multiple closely spaced states, the off-diagonal state blocks of the Jacobian may be important. We therefore also consider a preconditioned Krylov approximation to the
inverse Jacobian.

\subsection{Preconditioned Krylov-subspace approximation for the inverse of the Jacobian}

The dominant cost of Equation~(\ref{eq:si_jvp_bordered}) arises from
$G(v_m)$. We construct an inexpensive approximation to the residual
Jacobian, by omitting this term while retaining all other
terms, including those coupling different electronic states. The approximate response
satisfies
\begin{equation}
 \begin{bmatrix}D&-N_m^\dagger\\N_m&0\end{bmatrix}
 \begin{bmatrix}\widetilde{\delta\xi}_m\\
 \widetilde{\delta\boldsymbol\lambda}_m\end{bmatrix}
 =\begin{bmatrix}V_m^\dagger\boldsymbol\lambda_m\\
 \delta\mathbf c_m-V_m\xi_m\end{bmatrix},
 \label{eq:si_approx_jvp_bordered}
\end{equation}
which gives
\begin{align}
 S_m\widetilde{\delta\boldsymbol\lambda}_m
 &=\delta\mathbf c_m-V_m\xi_m-N_mD^{-1}V_m^\dagger\boldsymbol\lambda_m,
 \label{eq:si_approx_multiplier}\\
 (\widetilde{\mathcal J}\mathbf v)_m
 &=D^{-1}V_m^\dagger\boldsymbol\lambda_m-v_m
 +D^{-1}N_m^\dagger\widetilde{\delta\boldsymbol\lambda}_m.
 \label{eq:si_approx_J}
\end{align}
Here $\widetilde{\mathcal J}$ approximates the residual Jacobian
$\mathcal J$.

The first two terms on the right-hand side of Equation~(\ref{eq:si_approx_J}) define a simple
operator $\mathcal B$ in the amplitude space,
\begin{equation}
 (\mathcal B\mathbf v)_m=D^{-1}\sum_{n=1}^{m}\lambda_{nm}v_n-v_m.
 \label{eq:si_B}
\end{equation}
This operator is lower triangular in the state indices and diagonal
within each particle-hole  block. Its inverse can be applied by
forward substitution, whereby for $\mathbf x=\mathcal B^{-1}\mathbf y$,
\begin{equation}
 x_m=(\lambda_{mm}D^{-1}-I)^{-1}
 \left[y_m-D^{-1}\sum_{n<m}\lambda_{nm}x_n\right].
 \label{eq:si_Binv}
\end{equation}
The inversion in parentheses is elementwise in the particle-hole (occupied-virtual molecular orbital) basis.

The final term of Equation~(\ref{eq:si_approx_J}) accounts for the variation
of the orthonormalization constraint Lagrange multipliers (i.e. \(\bm\lambda\)).  We collect these variations into a
single vector
\begin{equation}
 \mathbf z=
 \begin{bmatrix}
 \widetilde{\delta\boldsymbol\lambda}_1\\
 \vdots\\
 \widetilde{\delta\boldsymbol\lambda}_{N_s}
 \end{bmatrix}
 \in\mathbb R^{N_\lambda},
 \qquad N_\lambda=\frac{N_s(N_s+1)}{2},
 \label{eq:si_z}
\end{equation}
where $N_\lambda$ is the total number of Lagrange multipliers.
Equation~(\ref{eq:si_approx_multiplier}) defines a linear map
$\mathbf z=\mathcal L\mathbf v$, while
Equation~(\ref{eq:si_approx_J}) defines the contribution of these
multiplier variations to the Jacobian-vector product through
$(\mathcal U\mathbf z)_m=D^{-1}N_m^\dagger z_m$, where $z_m$
is the block of $\mathbf z$ containing the $m$ Lagrange multiplier
variations associated with state $m$. Thus, the approximate
Jacobian takes the form
\begin{equation}
 \widetilde{\mathcal J}=\mathcal B+\mathcal U\mathcal L.
 \label{eq:si_lowrank_J}
\end{equation}
The response of the Lagrange multipliers therefore enters as a
low-rank correction to $\mathcal B$, with
$\operatorname{rank}(\mathcal U\mathcal L)\leq N_\lambda$.

To obtain the inverse action of \(\widetilde{\mathcal J}\) on a vector $\mathbf y$, we seek
$\mathbf x$ such that
\begin{equation}
 \mathcal B\mathbf x+\mathcal U\mathbf z=\mathbf y,
 \qquad \mathbf z=\mathcal L\mathbf x.
 \label{eq:si_prec_inverse_system}
\end{equation}
The first equation gives
$\mathbf x=\mathcal B^{-1}\mathbf y-\mathcal B^{-1}\mathcal U\mathbf z$.
Inserting this expression into the second equation reduces the
problem to the small constraint-space system
\begin{equation}
 (I_{N_\lambda}+\mathcal L\mathcal B^{-1}\mathcal U)\mathbf z
 =\mathcal L\mathcal B^{-1}\mathbf y.
 \label{eq:si_small_prec_solve}
\end{equation}
The solution is substituted back into the expression for $\mathbf x$.
Equivalently, the inverse can be expressed using the Woodbury formula,
\begin{equation}
\widetilde{\mathcal J}^{-1}
 =\mathcal B^{-1}-\mathcal B^{-1}\mathcal U
 (I_{N_\lambda}+\mathcal L\mathcal B^{-1}\mathcal U)^{-1}
 \mathcal L\mathcal B^{-1}.
 \label{eq:si_preconditioner}
\end{equation}
The approximate Jacobian inverse $\widetilde{\mathcal J}^{-1}\approx\mathcal J^{-1}$ therefore
requires no additional applications of $G$. The inverse involves
elementwise operations in the particle-hole space and a dense linear solve of dimension
$N_\lambda$, rather than $N_sN_{\rm ph}$. The small matrix can be
constructed and factored once for a given stationary shadow solution
and reused in subsequent inverse Jacobian applications.

Equations~(\ref{eq:si_Binv})-(\ref{eq:si_preconditioner}) assume that
$\mathcal B$ and the small constraint-space matrix are nonsingular.
In particular, a diagonal denominator $\lambda_{mm}-(\epsilon_a-\epsilon_i)$
can become small and has to be guarded.

The propagation of the auxiliary CIS amplitudes \(\bm\eta\) can be done by 
applying the inverse Jacobian to the residual in Equation~(\ref{eq:si_electronic_eom}).
Rather than construct $\mathcal J^{-1}$, 
we use the generalized minimal residual (GMRES) method  to solve
\begin{equation}
 \mathcal J \widetilde{\mathcal{J}}^{-1}\mathbf y=-\omega^2 f(\boldsymbol\eta),\qquad
 \ddot{\bm\eta}=\widetilde{\mathcal{J}}^{-1}\mathbf y.
 \label{eq:si_gmres}
\end{equation}
Each GMRES iteration involves an application of the
preconditioner followed by the exact residual-Jacobian
action in Equation~(\ref{eq:si_jvp_final}), requiring
one additional application of the Coulomb-exchange
operator $G$. In shadow MD, the linear system in
Equation~(\ref{eq:si_gmres}) need not be solved to full
convergence, provided the approximate inverse-Jacobian
action maintains sufficiently small residuals for stable
auxiliary electronic dynamics.

\section{Analytical nuclear gradients}
\label{sec:si_gradients}

The nuclear forces on state $m$ are obtained from the gradient
of the corresponding shadow potential-energy surface,
Equation~(\ref{eq:si_state_potential}), at fixed auxiliary
electronic variables $\boldsymbol\Phi$.
The state-specific shadow energy functional
in Equation~(\ref{eq:si_row_functional}) is stationary with
respect to $\Psi_m$ and $\boldsymbol\lambda_m$, and therefore we have
\begin{equation}
 \left.\frac{d\mathcal U_{{\rm BO},m}}{dq}
 \right|_{\boldsymbol\Phi}
 =
 \frac{dV}{dq}
 +
 \left.\frac{\partial\widetilde{\mathcal E}_m}{\partial q}
 \right|_{\Psi_{\Phi,m},\boldsymbol\Phi,\boldsymbol\lambda_m},
 \label{eq:si_grad_row}
\end{equation}
where $q$ denotes a Cartesian nuclear coordinate.
Thus, the nuclear derivatives of the stationary shadow states
and the associated Lagrange multipliers are not required.

For CIS, the nuclear gradients follow the conventional
analytical CIS gradient formulation\cite{frisch:1992:systematic}, with the
CIS excitation energy replaced by the shadow excitation energy
in Equation~(\ref{eq:si_shadow_omega}).
The response of the ground-state
molecular orbitals is accounted for using the standard
Z-vector approach\cite{schaefer:1984:evaluation}, with the orbital derivatives
of the shadow excitation energy defining the modified
right-hand side of the Z-vector equation.

\section{Extended-Lagrangian molecular dynamics}
\label{sec:si_dynamics}

\subsection{Time integration}

Following the standard extended Lagrangian Born-Oppenheimer MD integration scheme\cite{ANiklasson09,PSteneteg10},
the nuclear equations of motion are integrated using the
standard velocity-Verlet algorithm, while the auxiliary
electronic CIS amplitudes \(\bm\eta\) are propagated using a modified
Verlet scheme with a weak dissipative term,
\begin{align}
 \boldsymbol\eta(t+\Delta t)
 &=2\boldsymbol\eta(t)-\boldsymbol\eta(t-\Delta t)
+\Delta t^2\ddot{\boldsymbol\eta}(t)
 +\alpha\sum_{k=0}^{k_{\max}}c_k
 \boldsymbol\eta(t-k\Delta t).
 \label{eq:si_auxiliary_verlet}
\end{align}
The acceleration of the auxiliary electronic amplitudes
$\ddot{\boldsymbol\eta}(t)$ is obtained from
Equation~(\ref{eq:si_electronic_eom}).
The dissipative term suppresses the accumulation of
numerical noise in the auxiliary electronic dynamics.
The dimensionless parameter $\kappa=\omega^2\Delta t^2$ (for \(\omega^2\) in Equation~(\ref{eq:si_electronic_eom})),
the dissipation parameter $\alpha$, and the coefficients
$\{c_k\}$ appearing in the modified
Verlet scheme are chosen following Ref.~\citenum{ANiklasson09}.

At the initial step in the MD, a conventional CIS
eigenvalue problem is solved to obtain the converged
excitation amplitudes $\boldsymbol\xi^{\rm ref}$ for all
propagated electronic states. The auxiliary amplitudes
and their time histories are initialized as
\begin{equation}
 \boldsymbol\eta(t_0-k\Delta t)
 =\boldsymbol\xi^{\rm ref}(t_0),
 \qquad k=0,\ldots,k_{\max}.
\end{equation}
Subsequently, the auxiliary amplitudes are propagated
according to the extended-Lagrangian equations of motion,
without further iterative CIS eigensolutions.

In addition to the auxiliary excited-state amplitudes, we
propagate an auxiliary ground-state density matrix following
the conventional XL-BOMD formulation. The propagated
density matrix serves as an initial guess for ground-state
SCF at each time step.

\subsection{Parallel transport of electronic amplitudes}

The auxiliary CIS amplitudes $\boldsymbol\eta$ are represented
in the occupied-virtual molecular orbital basis, which changes
as the nuclei move. To maintain a consistent representation
of the auxiliary electronic variables in the Verlet integration,
the amplitudes and their retained time histories are transported
between the molecular orbital bases at successive nuclear
configurations.

Let $S^{\rm MO}$ denote the overlap matrix between the molecular
orbitals at times $t+\Delta t$ and $t$, with matrix elements
\begin{equation}
 S^{\rm MO}_{pq}
 = \langle \psi_p(t+\Delta t) | \psi_q(t) \rangle,
\end{equation}
where \(\psi_p\) is a molecular orbital.
To transport the CIS amplitudes while preserving their
mutual inner products, we seek orthogonal transformations
that maximize the overlap between the corresponding
occupied and virtual molecular orbitals at successive
time steps.
To this end, we perform singular value decompositions of the
occupied-occupied and virtual-virtual overlap blocks,
\begin{equation}
 S^{\rm MO}_{\rm occ} = U_{\rm occ}\Sigma_{\rm occ}V_{\rm occ}^{\rm T},
 \qquad
 S^{\rm MO}_{\rm virt} = U_{\rm virt}\Sigma_{\rm virt}V_{\rm virt}^{\rm T},
\end{equation}
where $i,j$ and $a,b$ denote occupied and virtual molecular
orbitals, respectively. The orthogonal transformations are
then given by
\begin{equation}
 Q_{\rm occ}=U_{\rm occ}V_{\rm occ}^{\rm T},
 \qquad
 Q_{\rm virt}=U_{\rm virt}V_{\rm virt}^{\rm T}.
\end{equation}
The auxiliary amplitudes of each electronic state are then
transported to the new molecular orbital basis according to
\begin{equation}
 \eta_m \longmapsto
 Q_{\rm occ}\eta_m Q_{\rm virt}^{\rm T},
 \label{eq:si_auxiliary_transport}
\end{equation}
where $\eta_m$ is expressed as a matrix with occupied and
virtual orbital indices. 
The same transformation is applied to all retained amplitudes
in the Verlet history.

\subsection{Summary of the shadow MD algorithm}

Starting from the nuclear and auxiliary electronic variables
at time $t$, a molecular dynamics time
step proceeds as follows, where the nuclei are propagated with the velocity-Verlet algorithm:

\begin{enumerate}
 \item Advance the nuclear velocities by a half time step
 and the nuclear coordinates by a full time step.

 \item Propagate the auxiliary ground-state density matrix
 and the auxiliary CIS amplitudes, the latter according to
 Equation~(\ref{eq:si_auxiliary_verlet}).

 \item Perform ground-state SCF at the new
 nuclear configuration, using the propagated auxiliary
 density matrix as the initial guess.

 \item Transport the auxiliary CIS amplitudes and their
 retained time histories to the new molecular orbital basis
 according to Equation~(\ref{eq:si_auxiliary_transport}).

 \item Obtain the stationary shadow amplitudes
 $\boldsymbol\xi$ from Equations~(\ref{eq:si_cis_lambda})
 and (\ref{eq:si_cis_xi}), and evaluate the state-specific
 shadow energies and the nuclear forces on the selected
 potential-energy surface.

 \item Evaluate the residual
$f(\boldsymbol\eta)=\boldsymbol\xi-\boldsymbol\eta$
and compute $\mathcal K f(\boldsymbol\eta)$ for the next
auxiliary amplitude update, using the procedure described in Sec.~\ref{sec:si_jacobian}.

 \item Complete the nuclear velocity update using the
 nuclear forces at the new configuration.
\end{enumerate}

\section{Nonadiabatic molecular dynamics}
\label{sec:si_namd}

Nonadiabatic MD simulations are performed
using the trajectory surface hopping
method following its implementation in
PYSEQM\cite{VAthavale26b}. 
Along a nuclear trajectory, the time-dependent electronic
expansion coefficients $b_m$ are propagated according to
\begin{equation}
 \dot b_m(t)=-\frac{i}{\hbar}\Omega_m(t)b_m(t)
 -\sum_n b_n(t)\tau_{mn}(t),
 \label{eq:si_electronic_propagation}
\end{equation}
where $\Omega_m$ is the excitation energy of state $m$ and
\begin{equation}
 \tau_{mn}(t)=
 \left\langle\Psi_m(t)\middle|
 \frac{d}{dt}\Psi_n(t)\right\rangle
 \label{eq:si_time_derivative_coupling}
\end{equation}
is the time-derivative coupling between electronic states
$m$ and $n$. The time-derivative couplings are evaluated
numerically from the overlaps between electronic states
at successive time steps\cite{izmaylov:2015:Fast}.

In conventional CIS-based trajectory surface hopping,
the excitation energies and electronic states entering
these expressions are obtained by iteratively solving
the CIS eigenvalue problem at each nuclear configuration.
In shadow MD, these are replaced by the shadow excitation
energies $\widetilde\Omega_m$ and the stationary shadow
electronic states $\Psi_{\Phi,m}$, respectively.
The stationary shadow states approach mutual orthonormality
as the residual $f(\boldsymbol\eta)$ approaches zero, by
virtue of the orthonormality constraints in
Equation~(\ref{eq:si_stat_lower}). The small deviations
from exact orthonormality are neglected in the electronic
propagation and the evaluation of the time-derivative
couplings.
The nuclear forces on the active electronic state are
obtained from the corresponding shadow potential-energy
surface, as described in Sec.~\ref{sec:si_gradients}.

The auxiliary amplitudes of all included electronic states
are propagated throughout the trajectory, independently
of which electronic state is active. A surface hop changes the
potential-energy surface governing the nuclear dynamics
without interrupting the extended-Lagrangian propagation
of the auxiliary electronic variables. The remaining
aspects of the trajectory surface hopping algorithm follow
the existing implementation in PYSEQM\cite{VAthavale26b}.

\section{Computational details}
\label{sec:si_computational_details}

All electronic structure calculations and MD
simulations were performed using PYSEQM\cite{VAthavale25}, employing
the AM1 semiempirical Hamiltonian. The ground-state
Hartree-Fock calculations were converged to a threshold
of \(10^{-9}\)~eV. Conventional CIS calculations, including those used
for initialization and reference calculations, were performed
using the Davidson eigensolver with an eigenvector residual
norm threshold of $10^{-7}$.

For shadow MD, the extended-Lagrangian integration of the auxiliary
electronic variables in
Equation~(\ref{eq:si_auxiliary_verlet}) was performed
with the values for $\kappa,\alpha$, and \(\{c_k\}\)
corresponding to $k_{\max}=6$ as given in Ref.~\cite{ANiklasson09}.

The reference geometry of uracil used to construct the
potential-energy curves (Fig. 1a) and the starting geometries for
the single-surface excited-state MD simulations of perylene (Fig. 1b)
and 2,3-PPE (Fig. 2a) are provided in Sec.~\ref{sec:si_geometries}.

For the single-state shadow MD simulations of perylene,
the residual Jacobian was approximated by
$\mathcal J\approx j_0 I$, with $j_0=-1.053$.
For the multistate adiabatic and nonadiabatic simulations
of 2,3-PPE (Fig. 2 in main text), two iterations of preconditioned GMRES
were used to approximate the action of the inverse
residual Jacobian, as described in
Sec.~\ref{sec:si_jacobian}.

Single-surface excited-state molecular dynamics of 2,3-PPE, 
as well as the trajectory surface hopping dynamics (Fig. 2 in main text)
were performed using a nuclear
integration time step of 0.025~fs.
For the trajectory surface hopping simulations, the initial nuclear coordinates and velocities were sampled from
a ground-state Langevin molecular dynamics trajectory run for 1~ns
at 300~K with a friction coefficient of 20~ps$^{-1}$  and an
integration time step of 0.5~fs.  After discarding an initial equilibration period, 1000 equispaced snapshots were extracted. These initial configurations were used to run
an ensemble of 1000 surface-hopping trajectories initialized on
the $S_2$ electronic state and propagated for 100~fs
with a nuclear integration time step of 0.025~fs,
including the three lowest singlet excited states
($S_1$-$S_3$). The same set of initial conditions
was used for the conventional CIS and shadow trajectory
surface hopping simulations.

\section{Molecular geometries}
\label{sec:si_geometries}

The Cartesian coordinates of the molecular geometries
used are
given below. All coordinates are in \AA.

\subsection{Uracil}
\begingroup\footnotesize
\begin{verbatim}
H     -2.02541300    -1.51774200     0.00000000
H     -0.02186100     1.99576700     0.00000000
H      2.18239100    -1.60258600     0.00000000
H     -0.02665900    -2.79171900     0.00000000
C     -1.23929000     0.35982500     0.00000000
C      1.27971800     0.39209400     0.00000000
C      1.24372900    -1.06457700     0.00000000
C      0.05575500    -1.70957900     0.00000000
O     -2.30880300     0.95476300     0.00000000
O      2.28738700     1.09293600     0.00000000
N     -1.13951500    -1.02636400     0.00000000
N      0.00000000     0.97895100     0.00000000
\end{verbatim}
\endgroup

\subsection{Perylene}
\begingroup\footnotesize
\begin{verbatim}
C     -2.88692027     2.40975674     0.00000000
C     -3.56071146     1.20129137     0.00000000
C     -2.84922871    -0.00003084     0.00000000
C     -1.41927145    -0.00001105     0.00000000
C     -0.71657691     1.23409067     0.00000000
C     -1.49368580     2.42173404     0.00000000
C      0.71652561     1.23409297     0.00000000
C      1.49359219     2.42174596     0.00000000
C      2.88682749     2.40980829     0.00000000
C      3.56067004     1.20136932     0.00000000
C      2.84922847     0.00002663     0.00000000
C      1.41927103     0.00001209     0.00000000
C      0.71657567    -1.23408539     0.00000000
C      1.49368474    -2.42172610     0.00000000
C      2.88691944    -2.40975568     0.00000000
C      3.56071701    -1.20129386     0.00000000
C     -0.71652667    -1.23409182     0.00000000
C     -1.49359128    -2.42174699     0.00000000
C     -2.88682619    -2.40981147     0.00000000
C     -3.56067295    -1.20137488     0.00000000
H     -3.44031699     3.34490745     0.00000000
H     -4.64830673     1.20625929     0.00000000
H     -1.02415177     3.40082113     0.00000000
H      1.02401880     3.40081082     0.00000000
H      3.44017356     3.34498728     0.00000000
H      4.64826620     1.20637263     0.00000000
H      1.02414771    -3.40081026     0.00000000
H      3.44029654    -3.34491776     0.00000000
H      4.64831337    -1.20625500     0.00000000
H     -1.02402383    -3.40081567     0.00000000
H     -3.44016285    -3.34499546     0.00000000
H     -4.64827043    -1.20638335     0.00000000
\end{verbatim}
\endgroup

\subsection{2,3-PPE}
\begingroup\footnotesize
\begin{verbatim}
C    -25.85264583   -10.05467990    -9.77940719
C    -26.30911287    -8.83239864   -10.24950077
C    -27.39893578    -8.74084589   -11.18327134
C    -27.87651434    -9.89453187   -11.70186490
C    -27.47790554   -11.17562774   -11.18590567
C    -26.55004764   -11.23792032   -10.12786652
C    -26.16360941   -12.47643201    -9.60709865
C    -25.90929986   -13.55903820    -9.16692396
C    -24.42867367   -14.67964376    -7.50524710
C    -25.52429533   -14.70887099    -8.45840688
C    -26.09145995   -15.95159631    -8.73755859
C    -25.66317517   -17.20162745    -8.21034061
C    -24.54588756   -17.12941631    -7.42136648
C    -23.95936559   -15.87971384    -7.01697883
C    -22.92412292   -15.97864268    -6.04570287
C    -22.01581221   -16.11067422    -5.25844709
C    -19.17044674   -14.68558460    -3.29769604
C    -20.38056392   -14.72621758    -4.01886950
C    -20.87824937   -16.02499955    -4.39759817
C    -20.22685802   -17.20465618    -3.93933687
C    -19.01791406   -17.13732863    -3.26050360
C    -18.52600585   -15.84566256    -2.91416164
C    -17.24843417   -15.80525490    -2.28983501
C    -16.07196481   -15.97952082    -1.96220445
C    -12.37743884   -16.02850711    -0.00347913
C    -13.06651842   -14.88385614    -0.16060146
C    -14.32084392   -14.89071203    -0.80897981
C    -14.84728721   -16.08716645    -1.28806945
C    -14.11098901   -17.27266884    -1.26861822
C    -12.87728392   -17.24181169    -0.56694957
H    -25.93477187    -7.87947119    -9.81755076
H    -27.84001322    -7.77012710   -11.43944127
H    -28.60519342    -9.93741123   -12.51023793
H    -27.82660040   -12.03567841   -11.76166126
H    -24.14210628   -13.69390494    -7.14796032
H    -26.99428731   -15.99823251    -9.39454576
H    -26.18299023   -18.15850593    -8.37455477
H    -24.04299611   -18.12555222    -7.16779832
H    -18.71204322   -13.75035203    -3.00882961
H    -20.77048265   -13.81186571    -4.42801004
H    -20.60583097   -18.16708918    -4.26736895
H    -18.49047360   -17.99726421    -2.86466211
H    -11.41373451   -15.86330891     0.47742917
H    -12.62186469   -14.03676335     0.30173615
H    -14.83925401   -13.94543106    -0.89184210
H    -14.43307643   -18.21984339    -1.76945999
H    -12.26935300   -18.11500777    -0.51385376
H    -25.01922781   -10.25738772    -9.16457306
\end{verbatim}
\endgroup

\bibliography{References,SEDACS,References_new}